\documentclass[twocolumn]{aastex701}
\usepackage[horizontal=false,skipempty=true]{credits}

\newcommand{\Gaia}{\textit{Gaia}}
\newcommand{\MBH}{M_{\rm BH}}
\newcommand{\MHe}{M_{\rm He}}
\newcommand{\MZAMS}{M_{\rm ZAMS}}

\usepackage{lipsum}
\begin{document}

\title{How Low Can You Go? \Gaia{} Black Hole Companions Constrain the Binary Mass Ratio Distribution for Extremely Low Values of $q$}

\author[0000-0003-2431-981X]{D. M. Rowan}\thanks{NHFP Hubble Fellow}
\email{dmrowan@berkeley.edu}
\affiliation{Department of Astronomy, University of California, Berkeley, CA 94720, USA}

\author[0009-0004-9592-2311]{Serat M. Saad}
\email{saad.104@osu.edu}
\affiliation{Department of Astronomy, The Ohio State University, 140 West 18th Avenue,
Columbus, OH 43210, USA}
\affiliation{Center for Cosmology and Astroparticle Physics, The Ohio State University, Columbus, OH 43210, USA}

\author[0009-0001-1470-8400]{K. Z. Stanek}
\email{stanek.32@osu.edu}
\affiliation{Department of Astronomy, The Ohio State University, 140 West 18th Avenue,
Columbus, OH 43210, USA}
\affiliation{Center for Cosmology and Astroparticle Physics, The Ohio State University, Columbus, OH 43210, USA}

\author[0000-0001-6017-2961]{C. S. Kochanek}
\email{kochanek.1@osu.edu}
\affiliation{Department of Astronomy, The Ohio State University, 140 West 18th Avenue,
Columbus, OH 43210, USA}
\affiliation{Center for Cosmology and Astroparticle Physics, The Ohio State University, Columbus, OH 43210, USA}

\author[0000-0003-2377-9574]{Todd A. Thompson}
\email{thompson.1847@osu.edu}
\affiliation{Department of Astronomy, The Ohio State University, 140 West 18th Avenue,
Columbus, OH 43210, USA}
\affiliation{Center for Cosmology and Astroparticle Physics, The Ohio State University, Columbus, OH 43210, USA}
\affiliation{Department of Physics, The Ohio State University, 191 West Woodruff Avenue,
Columbus, OH 43210, USA}

\begin{abstract}
The black holes (BHs) discovered in \Gaia{} DR4 allow us to constrain the mass ratio distribution of massive binaries in a regime that was previously inaccessible to observations. Assuming that observed BH masses are set by the helium core masses of their progenitors, we construct the initial mass ratios $q$, the companion mass divided by the initial mass of the BH progenitor, for 21 of the \Gaia{} BH binaries. These mass ratios lie between $q \approx 0.01$ and $0.1$, below the range where the distribution has been measured for O-stars. We fit a power-law distribution, $p(q) \propto q^{\gamma}$, after modeling the \Gaia{} selection function with mock astrometric catalogs of analogs of each system. For a constant star formation rate, we find that a flat distribution ($\gamma = 0$) predicts too many companions more massive than the Sun, and the sample favors $\gamma=-1.46^{+0.42}_{-0.40}$. In this case, reconciling a flat initial mass ratio distribution with the observations would require a binary evolution mechanism where binaries with low-mass companions preferentially survive as star+BH binaries in au-scale orbits. If we instead jointly fit an exponential star formation history and $\gamma$, we find the \Gaia{} BH sample prefers a population that is mostly older than $\sim8$~Gyr with a slope of $\gamma=+0.9^{+1.2}_{-1.1}$, consistent with a flat distribution. The number of BHs with white dwarf (WD) companions can distinguish these two cases: an old population with a flat mass ratio distribution predicts about four times more WD+BH binaries for each star+BH binary than the fit with a constant star formation rate.
\end{abstract}

%% PASP uses Unified Astronomy Thesaurus (UAT) concepts:


\section{Introduction}

Binary star systems can be characterized by their initial primary masses, $M_1$, orbital periods, $P$, and 
mass ratios $q=M_2/M_1$, which together determine how they evolve \citep[e.g.,][]{Sana12, Moe17}. The mass ratio distribution is typically modeled as a power law $p(q) \propto q^{\gamma}$, often assumed to be flat with $\gamma = 0$. For O-type stars, \citet{Sana12} find $\gamma \approx 0$ for $q > 0.1$, and \citet{Moe17} find $\gamma \approx 0$ for $0.1 < q < 0.3$ with a steeper slope at larger $q$. On top of this, there is evidence for an excess of ``twins'' ($q \gtrsim 0.95$), for both eclipsing binaries and wide binaries of low-mass stars \citep[e.g.,][]{Pinsonneault06, ElBadry19}. 

Binary demographics are often limited to $q \gtrsim 0.1$ because detecting extreme mass ratio systems is observationally challenging. A solar-mass companion near an O-type star is thousands of times fainter in the optical, so high-contrast imaging or interferometry is required to detect low-$q$ binaries \citep[e.g.,][]{Pauwels23}. The orbital motion of the O-star caused by such a companion is also small, only a few km\,s$^{-1}$ in radial velocity, which is hard to measure given the broad absorption lines of O-stars. Eclipsing binaries can reveal companions with lower $q$ around O- and B-stars \citep{MoeDiStefano15, Naze25}, but only in orbits of a few days. As a result, the distribution of $q$ for massive stars below $q \approx 0.1$ is still poorly constrained.

Binaries with luminous stars and compact objects may give additional constraints on extreme mass ratio systems. Since the massive star has already become a black hole (BH), the low-mass companion is now the photometric primary. Historically, these star+BH binaries have been easiest to detect in close, accreting X-ray binaries \citep{Bolton72, Webster72, CorralSantana16}. However, complex selection biases \citep[e.g.,][]{Narayan05, Wu10} limit our ability to infer the properties of the broader BH population from this sample. BHs are also observed in gravitational wave mergers \citep{Abbott16, Abbott23, LIGO2026}, but these only probe binaries where both progenitors were massive stars.

The \Gaia{} mission finds BHs in wider, non-interacting binaries based on the astrometric orbit of the visible companion \citep{GaiaMission16}. Population synthesis models predicted that \Gaia{} would find tens to thousands of BHs with luminous companions in au-scale astrometric orbits \citep{Breivik17, Chawla22}. Two such systems were discovered in \Gaia{} DR3 \citep{ElBadry23a, ElBadry23b}, and 24 more have been discovered with \Gaia{} DR4 \citep{GaiaCollab24, GaiaCollab26}. These binaries have long periods (100s to 1000s of days) and are not (currently) interacting. The systems in \citet{GaiaCollab26} were selected based on a simple mass function cut ($f_M > 2\ M_\odot$) and a requirement that the BH is more than twice the mass of the visible star. Most of the BHs have masses of 7 to 13\,$M_\odot$, while most of the visible stars have masses of 0.7 to 1.0\,$M_\odot$. Additional searches have already identified other promising candidates by combining \Gaia{} astrometry with archival radial velocities \citep[e.g.,][]{Janssens26}. 

A star massive enough to produce one of these BHs had an initial mass of $\sim$20 to 85\,$M_\odot$, if the BH mass is the helium core mass of its progenitor \citep{Kochanek14, Woosley02}. Such stars live for only $\sim$10\,Myr, so in nearly all of these binaries the BH formed before its companion reached the main sequence \citep{Saad26}. For these binaries $M_1$ is therefore the initial mass of the progenitor and $M_2$ is the mass of the visible star, so their initial mass ratios lie between $q \approx 0.01$ and $0.1$, below the range where the distribution of $q$ has been measured for the massive progenitor stars of these BHs.

In this paper we use the \citet{GaiaCollab26} binaries to constrain the distribution of $q$ at these low values. For 21 of the \Gaia{} BHs, we compare the observed mass ratios with those expected from a power law, after modeling the \Gaia{} selection. We also test how the result depends on when the binaries formed.

\section{Modeling the mass ratio distribution} \label{sec:model}

We start from the sample of 26 star+BH binaries reported in \citet{GaiaCollab26} with {\tt confidence\_level = 1}. We remove \Gaia{} BH21, which has a white dwarf (WD) companion, and BH6 and BH10, which have hot subdwarf (sdB) companions. We also do not consider BH4, whose masses come from its spectroscopic orbit, and BH15, which has a combined astrometric and spectroscopic orbit. This leaves 21 star+BH binaries in the sample. 

\begin{figure*}
    \centering
    \includegraphics[width=0.95\linewidth]{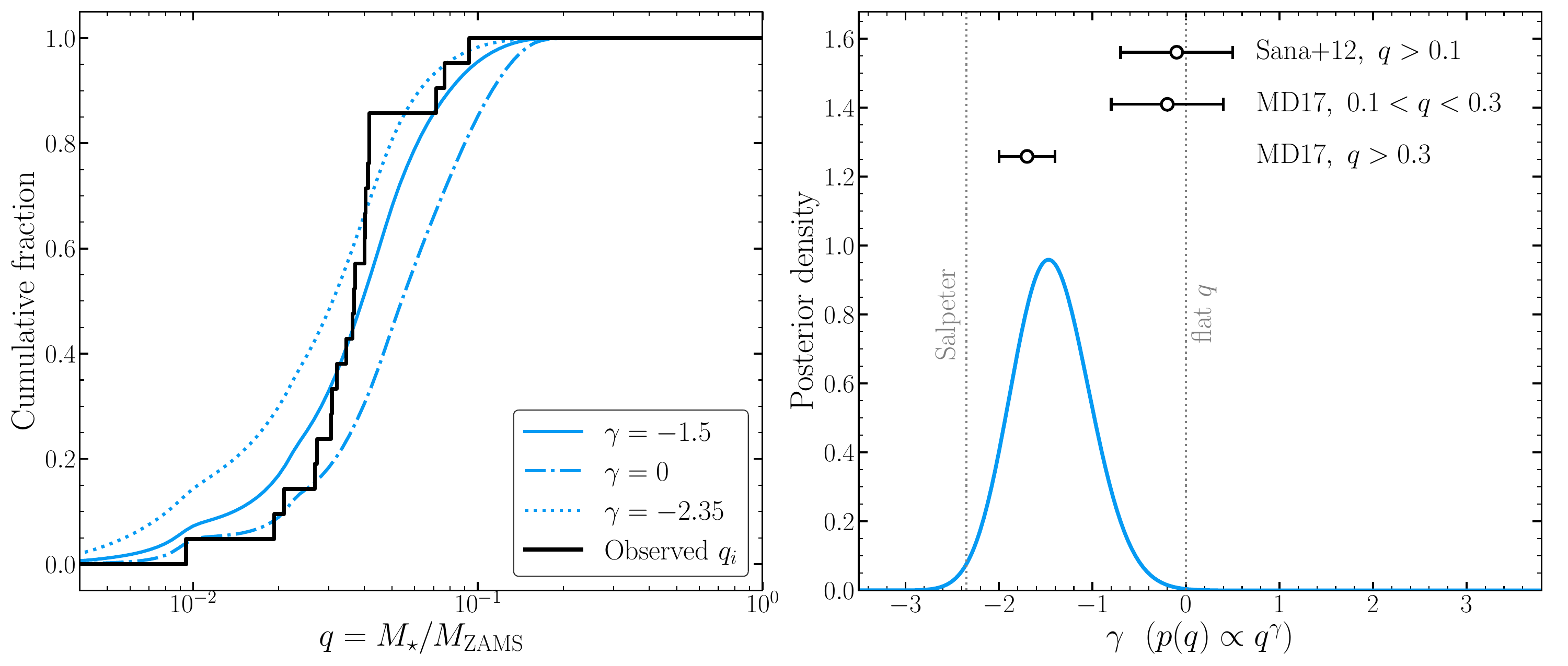}
    \caption{The left panel shows the cumulative distribution of the measured mass ratios for the 21 star+BH binaries (black). The blue lines show the predictions for a constant star formation rate with the best-fitting slope ($\gamma=-1.5$, solid), a flat mass ratio distribution ($\gamma=0$, dot-dashed), and a Salpeter slope ($\gamma=-2.35$, dotted). The right panel shows the posterior on $\gamma$. The black points show the slopes measured at $q>0.1$ for O-type primaries \citep{Sana12, Moe17}, and the vertical dotted lines mark a Salpeter slope and a flat $p(q)$.}
    \label{fig:q}
\end{figure*}

To estimate the initial mass ratio, $q$, we need the black hole progenitor mass. We approximate the BH mass $\MBH{}$ as the helium core mass of its progenitor \citep{Kochanek14} and use the massive star models of \citet{Woosley02} to get the initial mass. Over the range of BHs in the sample ($6.0$--$31.1\ M_\odot$), the relation is approximately linear with a zero-age main sequence (ZAMS) mass $\MZAMS{}= \MBH{}/0.375 + 2.5\ M_\odot$. Figure \ref{fig:q} shows the corresponding mass ratio distribution. The mass ratios range from $q=0.009$ to $q=0.093$ with a median of $q=0.037$.  

%For comparison, we also show a simple, inaccurate assumption that $MZAMS{} = MBH{}$, which gives $q$ about three times larger. We later show that both assumptions predict the same mass ratio distribution. 

For each star+BH system $i$, we draw a random population of mock companions, which we call analogs. Each simulated system differs from the observed system only in the companion mass, and therefore only in $q$, where we use a power-law mass ratio distribution $p(q \mid \gamma) \propto q^\gamma$.  The distribution of the mock population in $q$ is
\begin{equation} \label{eq:cond}
    p_i(q \mid \gamma) =
    \frac{p(q\mid\gamma)\, S_i(q)}{\int p(q'\mid\gamma)\, S_i(q')\, dq'},
\end{equation}
\noindent where the selection function $S_i(q)$ is the probability that a star of mass $q\MZAMS{}$ can be detected as a luminous, detached companion using the methods of \citet{GaiaCollab26}. The likelihood for $\gamma$ is then the product of $p_i(q_i)$ for each system in our sample, where $q_i$ is the measured mass ratio,  
\begin{equation}\label{eq:like}
    \mathcal{L}(\gamma) = \prod_{i=1}^{N} p_i(q_i \mid \gamma). 
\end{equation}
We assume a uniform prior for $\gamma$ over the range $-6 \leq \gamma \leq 4$, so the posterior probability is 
simply $p(\gamma \mid \{q_i\}) \propto \mathcal{L}(\gamma)$.

This assumes that $p(q \mid \gamma)$ is independent of BH mass, which may not be true, particularly if some fraction of the binaries are assembled dynamically \citep[e.g.,][]{Rastello23, Tanikawa24, DiCarlo24, MarinPina24}. Because we focus on determining the power-law exponent $\gamma$, our approach is fairly insensitive to the assumed mapping between the mass of the black hole and $\MZAMS$. The BH mass is fixed for each system $i$ so the only effect of changing the mapping is to change the values of $M_\star = q\MZAMS$. 
The power law in $q$ is then a power law in $M_\star$, 
\begin{equation}\label{eq:plsplit}
    p(q\mid\gamma) \propto q^{\gamma}
    = M_\star^{\gamma} \times M_{{\rm ZAMS},i}^{-\gamma}.
\end{equation}
\noindent The factor $M_{{\rm ZAMS},i}^{-\gamma}$ appears in both the numerator and the denominator of Equation \ref{eq:cond}, so it cancels. The slope $\gamma$ is therefore the same whether we use the helium core relation ($\MHe{} = \MBH{}$), the simpler $\MZAMS{} = \MBH{}$, or any other relation between the BH mass and the progenitor mass. Our ultimate model is not perfectly scale free because we adopt a minimum stellar mass of $0.1\ M_\odot$, but this is only important if there is a significant probability of detectable systems near this boundary.

In practice, the selection function $S_i$ is evaluated by building mock catalogs of the star+BH binaries and determining which are detected. We rewrite Equation \ref{eq:cond} as 
\begin{equation}\label{eq:sum}
    p_i(q_i \mid \gamma) =
    \frac{\sum_j w_j(\gamma)\, D_j\, \mathcal{N}(\ln q_i;\, \ln q_j,\, \sigma_i)}
         {\sum_j w_j(\gamma)\, D_j},
\end{equation}
\noindent where the sum is over the analogs $j$ of system $i$. The weight $w_j$ of analog $j$ is determined by the mass ratio distribution $p(q\mid\gamma)$ and a model for the star formation history of the Galaxy. The detection weight $D_j$ is the probability that such a system will be detected as a candidate given a model for the Galaxy and the candidate selection requirements.  The Gaussian $\mathcal{N}(\ln q_i;\, \ln q_j,\, \sigma_i)$ is the probability of the model companion mass given the measured companion mass and its
fractional error $\sigma_i$.

We draw $10^5$ mock companions for each BH with log-uniform masses between $0.1$ and $25\ M_\odot$, which are then weighted by $p(q \mid \gamma)$. We use the metallicity of the BH's companion, an age from the assumed star formation history, and stellar properties from MIST tracks and {\tt brutus} \citep{Choi16, Dotter16, Speagle25}. We do not count a binary where the companion has finished core-He burning as luminous, since our sample only includes BHs with main sequence or giant companions. Similarly, we do not count binaries where the luminous companions fill their Roche lobes as detectable because these would not be detached binaries. This assumption removes stars that may have overflowed as a red giant and since become detached. We discuss this further in \S\ref{sec:discussion}. 

We place each analog in a simple exponential disk model and include extinction with a three-dimensional dust map \citep{Bovy16, Green19}. We use a double exponential,
\begin{equation}
    \rho(R,z) \propto \exp\left(-\frac{R}{h_R}\right) \exp\left(-\frac{|z|}{h_z}\right)
\end{equation}
\noindent with $h_R = 2.5$~kpc and $h_z = 300$~pc, the default parameters of {\tt gaiamock} \citep{ElBadry24}. For the two metal-poor systems (BH3 and BH5), we use $h_z = 900$~pc and only consider ages between 10 and 13.5~Gyr. We give each binary mock DR4 astrometry with {\tt gaiamock} and fit its orbit. We use the same cuts described in \citet{GaiaCollab26} to determine if a BH is in their high-confidence class. First, the orbit has to be one that would be included in the DR4 {\tt Orbital} catalog. We use thresholds of $a_0 / \sigma_{a_0} \geq 5$, $\varpi/\sigma_\varpi \geq \max[7,\, 700\,(P/{\rm d})^{-2/3}]$, a goodness of fit $<25$, and an eccentricity uncertainty $\sigma_e < 0.5$. These are the limits obeyed by all 3.4 million orbital solutions published in DR4 \citep{Arenou26}.  The binary then has to pass the cuts used to select the BH candidates. We require an astrometric mass function $f_M > 2\ M_\odot$ and a lower limit on the BH mass that is more than twice the mass of the luminous star, $M_{\rm BH,min} > 2 M_\star$. \citet{GaiaCollab26} also use a bootstrap test for the reliability of the orbital solutions (their Appendix A), which we include as a pass rate measured from 2795 mock candidates.

%To account for small differences between the {\tt gaiamock} fits and the published solutions, we scale the {\tt gaiamock} significance by 0.96 and the parallax uncertainty by 1.04 based on the 2.6 million sources that have both. 

\begin{figure*}
    \centering
    \includegraphics[width=\linewidth]{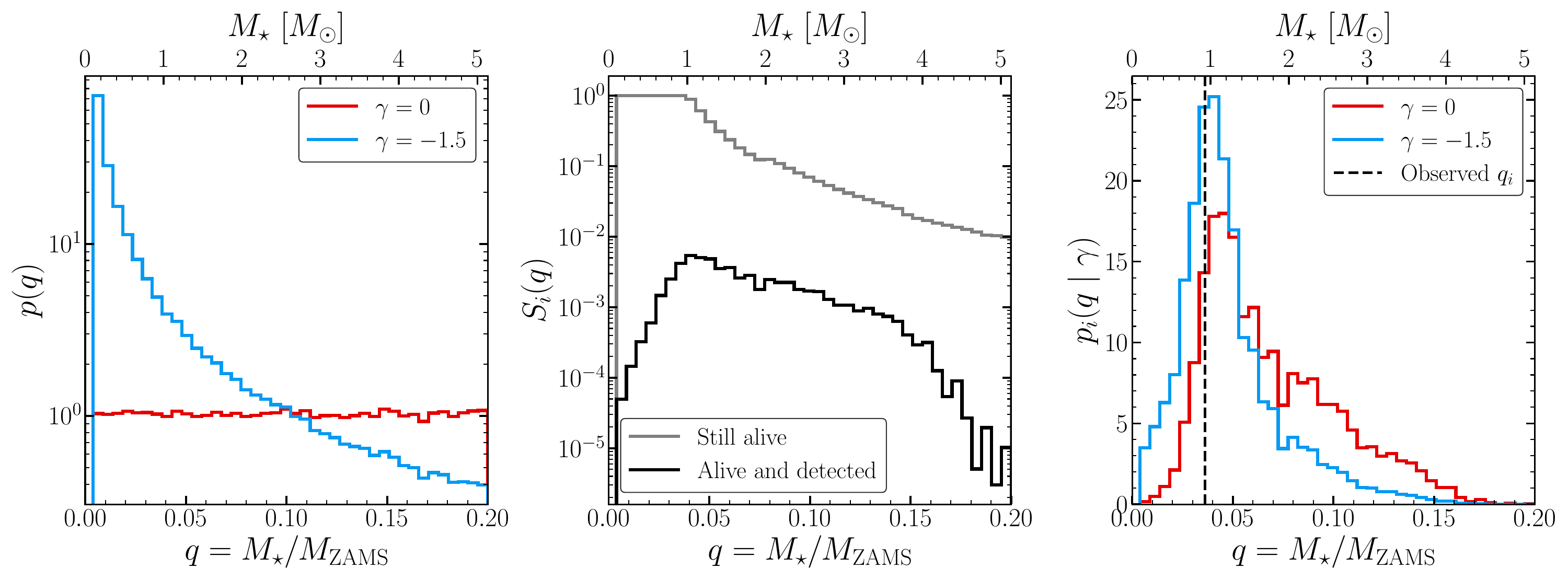}
    \caption{The terms of Equation \ref{eq:cond} for \Gaia{} BH1 using its $10^5$ mock analogs and a constant star formation rate. The left panel shows the mass ratio distribution for $\gamma=0$ (red) and $\gamma=-1.5$ (blue). The middle panel shows the selection function $S_i(q)$. The gray line shows the fraction of analogs where the companion is still alive (not compact objects), and the black line shows the fraction that are alive and detected as a high-confidence BH. The right panel shows the distribution of $q$ among the detected analogs, $p_i(q \mid \gamma)$, which is the normalized product of the left panel and the black line in the middle panel. The vertical black dashed line shows the measured $q_i$. The top axis of each panel shows the companion mass $M_\star = q\,\MZAMS{}$ for BH1 ($\MZAMS{} = 25.7\ M_\odot$). The conversion between $q$ and $M_\star$ is different for each system.}
    \label{fig:example}
\end{figure*}

Figure \ref{fig:example} shows the terms of Equation \ref{eq:cond} for \Gaia{} BH1 as an example. BH1 has $\MBH{} = 8.7\ M_\odot$, which corresponds to $\MZAMS{} = 25.7\ M_\odot$, and a $0.93\ M_\odot$ companion, so $q_i = 0.036$. Of the $10^5$ analogs, 6010 are detected. The left panel shows the mass ratio distributions $p(q \mid \gamma)$ for $\gamma=0$ and $\gamma=-1.5$. The middle panel shows the selection function $S_i(q)$, which does not depend on $\gamma$. All of the companions with $q \lesssim 0.035$ ($M_\star \lesssim 0.9\ M_\odot$) are still alive, and the surviving fraction decreases for more massive companions. The fraction of analogs that are both alive and detected rises steeply at small $q$, where the companions are faint, peaks near $q=0.04$, and then declines with the surviving fraction.  The rapid drop in $S_i(q)$ for small $q$ means that the minimum stellar mass has little effect on the results even for the $\gamma=-1.5$ intrinsic distribution.

There are no detected analogs at $q\gtrsim 0.15$ because the companions are massive enough that these systems fail the $M_{\rm BH, min} > 2 M_\star$ cut. The right panel shows the normalized product of the two, which is the distribution of $q$ among the detected analogs (Equation \ref{eq:cond}). For a flat $p(q)$, the detected analogs have a long tail to $q\approx0.15$. For $\gamma=-1.5$, this tail is suppressed and the distribution moves to smaller $q$. The value of each curve at the measured $q_i$ is the contribution of BH1 to the likelihood (Equation \ref{eq:like}). For BH1 alone, the two slopes differ by less than a factor of two, and no single system can distinguish between them. The constraint on $\gamma$ comes from the product over all 21 systems, each with its own selection function.

The observed mass ratio distribution is driven by two selection effects. First, more massive companions are brighter and detectable over a larger volume, so the detection probability increases roughly as $M_\star^{2.5}$ between $0.3$ and $2\ M_\odot$. Second, more massive companions have shorter lifetimes. For a constant star formation rate, the fraction of companions that are still alive decreases roughly as $M_\star^{-2.5}$ above $0.9\ M_\odot$. Together, these give a selection function that rises up to $\sim 1\ M_\odot$ and is then nearly flat in $\ln q$ up to the $M_{\rm BH, min} > 2 M_\star$ cut. If $p(q)$ were flat, most of the detected companions would have masses of $1$--$3\ M_\odot$.

We start by assuming a constant star formation rate over the 10~Gyr age of the disk. Figure \ref{fig:q} shows the posterior on $\gamma$. We find $\gamma = -1.46^{+0.42}_{-0.40}$, where we report the median and the 16th and 84th percentiles of the posterior. Table \ref{tab:models} compares the number of systems predicted in three ranges of $q$ for different models. A flat mass ratio distribution ($\gamma=0$) is disfavored, with $\Delta \ln \mathcal{L} = 5.4$ relative to the best-fitting slope. It predicts that 11.6 of the 21 systems should have $q>0.05$ and 3.1 should have $q>0.1$, whereas we observe three and zero, respectively. A Salpeter slope ($\gamma=-2.35$), which would correspond to random pairing from the initial mass function, has $\Delta \ln\mathcal{L} = 2.5$. It predicts 8.3 systems with $q<0.025$, where we only observe three.  The estimated slope is not sensitive to how we model the data. We tested this by repeating the analysis varying the thresholds used to define the astrometric selection function, dropping individual BH targets, and adjusting the assumed exponential disk model scale height. The slope changes by less than 0.3 in all cases.

For comparison, \citet{Sana12} find a uniform mass ratio distribution with $\gamma=-0.1\pm0.6$ for O-star binaries with $q>0.1$ and periods up to about nine years. \citet{Moe17} find $\gamma=-0.2\pm0.6$ for $0.1 < q < 0.3$ and $\gamma=-1.7\pm0.3$ for $0.3 < q < 1.0$ for O-type primaries at the orbital periods of these systems ($\log P/{\rm d} = 3$). For a constant star formation rate, the slope we measure at $q<0.1$ is steeper than the \citet{Sana12} slope by 1.4 ($1.9\sigma$) and steeper than the \citet{Moe17} slope at $0.1 < q < 0.3$ by 1.3 ($1.7\sigma$). This would mean that the flat part of the mass ratio distribution does not continue below $q=0.1$.

\begin{deluxetable*}{lcccc}
\tablecaption{Observed and predicted initial mass ratios of the 21 star+BH binaries. The log-likelihood $\ln\mathcal{L}$ does not depend on the adopted $\MZAMS{}$, and only the differences between rows are meaningful. \label{tab:models}}
\tablehead{\colhead{Model} & \colhead{$\ln\mathcal{L}$} & \colhead{$q<0.025$} & \colhead{$0.025<q<0.05$} & \colhead{$q>0.05$}}
\startdata
Observed & & 3 & 15 & 3 \\
\hline
\multicolumn{5}{c}{Constant star formation rate ($s=0$)} \\
$\gamma=-1.5$ & $-5.1$ & 5.3 & 9.0 & 6.7 \\
$\gamma=0$ & $-10.5$ & 3.0 & 6.4 & 11.6 \\
$\gamma=-2.35$ & $-7.6$ & 8.3 & 8.7 & 4.1 \\
\hline
\multicolumn{5}{c}{Old population ($s=0.5\ {\rm Gyr}^{-1}$)} \\
$\gamma=+0.7$ & $-0.3$ & 4.5 & 12.3 & 4.3 \\
$\gamma=0$ & $-0.9$ & 5.2 & 12.7 & 3.1 \\
\enddata
\end{deluxetable*}

% don't think this is really needed 
%For example, analogs of $1.3\ M_\odot$ companion ($q=0.051$) of BH1 have lifetimes of 4.3~Gyr, so only 43\% of %the analogs at this mass ratio are still alive for a constant star formation rate. A $2.2\ M_\odot$ companion %($q=0.086$) has a lifetime of 1.05~Gyr, so only 11\% are still alive. Companions with $M_\star < 1\ M_\odot$ have %lifetimes longer than the age of the disk.

While $\gamma=-1.5$ is the best-fitting slope, a power law does not describe all aspects of the observed distribution. The model predicts 9.0 systems with $0.025 < q < 0.05$, where we observe 15 (Table \ref{tab:models}). The companion masses are also not correlated with the BH masses (rank correlation coefficient of 0.03). Instead, 14 of the 21 companions have masses between $0.7$ and $1.0\ M_\odot$ for BHs between 6 and $31\ M_\odot$.  The selection function naturally suppresses the low-mass end of the observed distribution. A high-mass cutoff roughly fixed in companion mass rather than in mass ratio suggests that stellar evolution and the ages of the binaries are important, so we experimented with relaxing the assumption of a constant star formation rate.

Our models supply both the age $t_j$ and mass-dependent lifetime $\tau_j(q_j M_{{\rm ZAMS},i})$ for each analog so we can weight them for any assumed star formation history. We use a simple star formation history that varies exponentially with age,
\begin{equation} \label{eq:sfh}
    p(t \mid s) = \frac{s\, e^{st}}{e^{sT}-1},
\end{equation}
\noindent where $t$ is the age of the binary, $T=10$~Gyr is the age of the disk, and $s^{-1}$ is the characteristic timescale of the star formation history. Note that $s$ can be negative, corresponding to a star formation rate increasing towards the present day. As before, we only draw ages between 10 and 13.5~Gyr for BH3 and BH5. The selection function for a given $s$ is then
\begin{equation} \label{eq:sel}
    S_i(q \mid s) = \int_0^{\min[T,\, \tau(q M_{{\rm ZAMS},i})]} p(t\mid s)\, D_i(q, t)\, dt,
\end{equation}
\noindent where $D_i(q,t)$ is the probability that an analog of system $i$ with mass ratio $q$ and age $t$ is detected, averaged over positions in the disk and orbital orientations. For $s=0$, this is equivalent to the selection function $S_i(q)$ in Equation \ref{eq:cond}. Equations \ref{eq:cond} and \ref{eq:like} then become
\begin{equation} \label{eq:cond2}
    p_i(q \mid \gamma, s) =
    \frac{p(q\mid\gamma)\, S_i(q \mid s)}{\int p(q'\mid\gamma)\, S_i(q' \mid s)\, dq'},
\end{equation}
\noindent and
\begin{equation}\label{eq:like2}
    \mathcal{L}(\gamma, s) = \prod_{i=1}^{N} p_i(q_i \mid  \gamma, s).
\end{equation}

\begin{figure*}
    \centering
    \includegraphics[width=\linewidth]{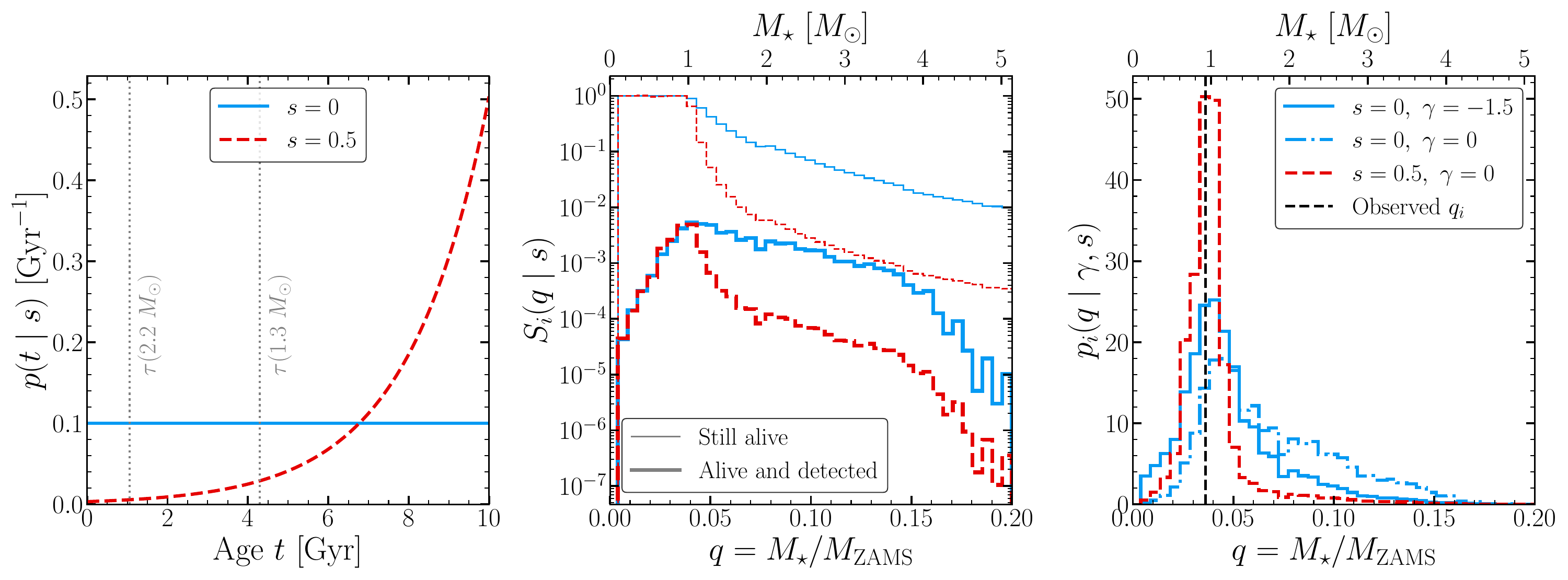}
    \caption{The effect of the star formation history on the analogs of \Gaia{} BH1 for a constant star formation rate ($s=0$, blue) and an old population ($s=0.5\ {\rm Gyr}^{-1}$, red). The left panel shows the age distribution $p(t\mid s)$ (Equation \ref{eq:sfh}). The vertical dotted lines show the lifetimes of $2.2\ M_\odot$ and $1.3\ M_\odot$ companions. The middle panel shows the selection function $S_i(q \mid s)$. The thin lines show the fraction of analogs where the companion is still alive, and the thick lines show the fraction that are alive and detected as a high-confidence BH. The right panel shows the distribution of $q$ among the detected analogs, $p_i(q \mid \gamma, s)$, for $\gamma=-1.5$ (solid) and $\gamma=0$ (dot-dashed) with a constant star formation rate, and for $\gamma=0$ with an old population (dashed). The vertical black dashed line shows the measured $q_i$. The top axes show the companion mass $M_\star$ for BH1, as in Figure \ref{fig:example}.}
    \label{fig:age_example}
\end{figure*}

Figure \ref{fig:age_example} shows how the star formation history changes the terms of Equation \ref{eq:cond2} for BH1. The left panel shows the age distributions for a constant star formation rate ($s=0$) and for an old population ($s=0.5\ {\rm Gyr}^{-1}$). For the old population, few of the analogs are young enough for a massive companion to still be alive. The fraction of surviving companions decreases from 43\% to 5\% at $1.3\ M_\odot$ and from 11\% to 0.5\% at $2.2\ M_\odot$, while all of the companions with $M_\star < 1\ M_\odot$ are still alive. The middle panel shows the corresponding selection functions. The two agree for $q < 0.04$, but at larger mass ratios there are 10 to 30 times fewer star+BH binaries that are alive and detected for the old population.

%The degeneracy is not exact, because $\gamma$ changes the distribution at all $q$ while $s$ only affects companions above $\sim 1\ M_\odot$. The four systems with companions more massive than $1.3\ M_\odot$ limit how old the population can be.

\begin{figure*}
    \centering
    \includegraphics[width=0.95\linewidth]{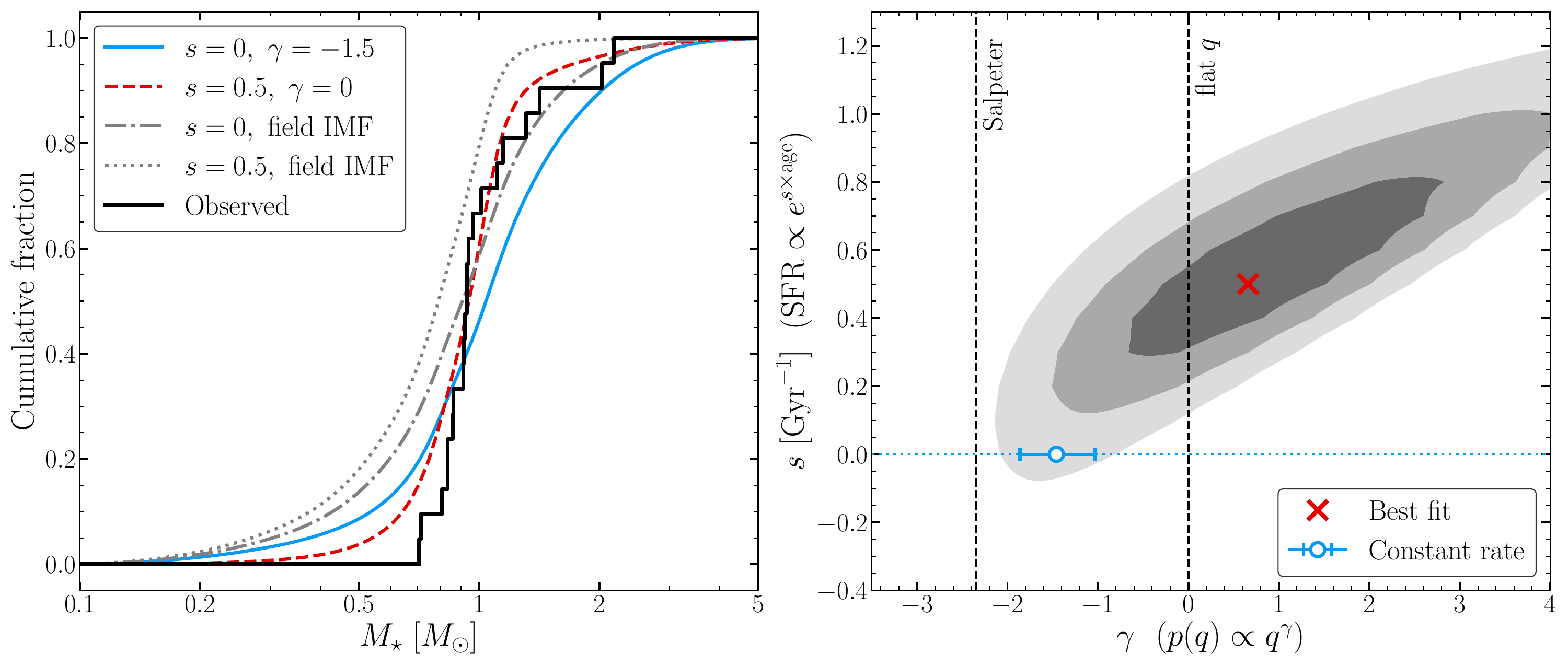}
    \caption{The left panel shows the cumulative distribution of the companion masses for the 21 star+BH binaries (black). The blue line shows the best-fitting slope for a constant star formation rate, and the red dashed line shows a flat $p(q)$ for an old population. The gray lines show companions drawn from the field mass function for a constant star formation rate (dot-dashed) and an old population (dotted). The right panel shows the likelihood $\mathcal{L}(\gamma, s)$ (Equation \ref{eq:like2}). The gray bands show where $\ln \mathcal{L}$ is within 1.15, 3.09, and 5.9 of the maximum (red cross), which correspond to 68\%, 95\%, and 99.7\% for a two-dimensional Gaussian. The blue point shows the fit for a constant star formation rate ($s=0$, blue dotted line). The vertical black dashed lines mark a Salpeter slope and a flat $p(q)$.}
    \label{fig:age}
\end{figure*}

Figure \ref{fig:age} shows the joint likelihood $\mathcal{L}(\gamma, s)$. There is a partial degeneracy between $\gamma$ and $s$ because reducing the numbers of higher-mass (ratio) companions can be achieved either by using a rapidly declining mass ratio distribution or by increasing the average age of the systems.  The four systems with companions more massive than $1.3\ M_\odot$ limit how old the population can be. Even a modest change in the star formation history changes the slope. An $e$-folding time of 8~Gyr ($s=\pm0.125\ {\rm Gyr}^{-1}$) gives $\gamma=-1.09$ for an older population and $\gamma=-1.73$ for a younger population. The best-fitting model has $s=0.5\ {\rm Gyr}^{-1}$ and $\gamma=+0.7$, and it is preferred over the best-fitting model with a constant star formation rate by $\Delta \ln \mathcal{L} = 4.8$ for one additional parameter. If we use a flat prior on $s$ between $-0.4$ and $1.6\ {\rm Gyr}^{-1}$ and marginalize over $s$, we find $\gamma = +0.9^{+1.2}_{-1.1}$, consistent with a flat distribution. Marginalizing over $\gamma$ gives $s=0.51\pm0.17\ {\rm Gyr}^{-1}$. For an old population, a flat $p(q)$ is consistent with the data (Table \ref{tab:models}), and the slope is consistent with the measurements at $0.1 < q < 0.3$.

Whether or not the flat mass ratio distribution measured at $q>0.1$ continues to lower mass ratios therefore depends on when the star+BH binaries formed. If they formed throughout the lifetime of the disk, the distribution steepens below $q=0.1$. If they are mostly older than $\sim 8$~Gyr, a flat distribution is consistent with the data. The companion masses mildly prefer the latter.

\section{Discussion} \label{sec:discussion}

We use the population of star+BH binaries detected in the \Gaia{} astrometric catalog by \citet{GaiaCollab26} to infer the mass ratio distribution of their progenitors, modeled as a power law, $p(q) \propto q^\gamma$. To minimize the complexity of modeling the selection function, we only use the astrometric star+BH binaries included in \citet{GaiaCollab26} and exclude the binaries with subdwarf and white dwarf companions.  For a constant star formation rate, we find that $\gamma = -1.46^{+0.42}_{-0.40}$, steeper than the measurements of $\gamma\approx0$ from \citet{Sana12} and \citet{Moe17} for binaries with $q\geq 0.1$.  

Reconciling an intrinsically flat initial mass ratio distribution with the sample of \Gaia{} BHs would require some binary evolution mechanism where low-mass stars preferentially survive as star+BH binaries in au-scale orbits. Standard common envelope models predict the opposite trend, since the orbital energy available to eject the envelope increases with the companion mass \citep{Webbink84, Ivanova13}. This means that less massive companions should preferentially merge or end up in tight orbits. Alternatively, these binaries might have been assembled dynamically \citep[e.g.,][]{Rastello23, Tanikawa24, DiCarlo24, MarinPina24}. In this scenario, the companions are drawn from the stellar mass function of the cluster. Companions drawn from the initial mass function ($\gamma=-2.35$) are disfavored by only $\Delta\ln\mathcal{L}=2.5$ for a constant star formation rate (Figure \ref{fig:age}).

An alternative is an older population, in which more of the higher-mass companions have already evolved into compact objects. If we jointly model the star formation rate and $\gamma$, a flat initial mass ratio distribution is consistent with the data ($\gamma = +0.9^{+1.2}_{-1.1}$) if the star formation rate decayed on a $\sim 2$~Gyr timescale rather than remaining constant. We emphasize that $p(t \mid s)$ is the age distribution of the star+BH binaries, which is the product of the Galactic star formation history and the efficiency of BH formation. A positive value of $s$ could mean that star+BH binaries formed more efficiently earlier in the Galaxy's history, but this is inconsistent with the near-solar metallicities for the 19 systems that are on disk-like Galactic orbits. 

While $\gamma$ and $s$ are degenerate when we only use luminous star+BH binaries, the WD+BH remnants of these systems could break this degeneracy. In the mock populations, an old population with a flat mass ratio distribution has approximately four times more WD+BH binaries for each star+BH binary than the constant star formation rate population. Modeling the selection function of WD+BH binaries could then be used to infer the combination of $\gamma$ and $s$. This forward-modeling approach may also require some assumptions about mass transfer, since about half of the WD+BH progenitors in the mock populations we simulate here would have filled their Roche lobes before the end of core-He burning. 

Here we have also treated most of the properties of the star+BH binaries as perfectly known. When we draw mock analogs for each system, we use the catalog values of the black hole mass, orbital period, eccentricity, and parallax. Only the uncertainty on the companion mass $M_\star$ is included in the likelihood (Equation \ref{eq:sum}). The orbital periods are measured to better than 1\% for 15 of the 21 systems, but the BH masses have a median uncertainty of 10\%, and it is as large as 50\% for \Gaia{} BH5. For a power-law model of the mass ratio distribution, the progenitor mass cancels (Equation \ref{eq:plsplit}), so the uncertainty in the black hole mass does not change the measured mass ratios in a way that affects estimates of the power-law index $\gamma$. It only enters through the selection function, $S_i(q)$, which depends on the size of the astrometric orbit and the cuts on the astrometric mass function $f_M$ and the minimum BH mass $M_{\rm BH,min}$ used in constructing the \Gaia{} catalog. As a test, we double the companion mass uncertainties and find that $\gamma$ changes by only 0.02 for a constant star formation rate. A more careful treatment would use hierarchical Bayesian inference, where the likelihood of each system is marginalized over the posteriors of its parameters. This has been developed and applied to star+WD binaries in \Gaia{} DR3 \citep{Yamaguchi26}, and \citet{Vijaykumar26} use hierarchical Bayesian inference to model the distribution of black hole masses in the \Gaia{} DR4 catalog. 

For companions less massive than the BH, stable mass transfer will widen the orbit and can strip the envelope, producing a He WD or a hot subdwarf. Three of the 26 \Gaia{} BHs are consistent with this, and we exclude them from our sample. We treat the mock population the same way, removing analogs if the companion fills the Roche lobe. Without an underlying binary evolution or population synthesis model \citep[e.g.,][]{Breivik17}, this is not exact, since the cut also removes systems that only briefly overflow their Roche lobes and then contract as core-He burning stars before significant mass transfer occurs. More realistic mock populations including mass transfer prescriptions could be used to evaluate whether this significantly steepens the inferred mass ratio slope. 

The star+BH binaries discovered in \Gaia{} DR4 have already increased the number of known dormant BHs by more than a factor of five. Ongoing searches and follow-up efforts will almost certainly extend the sample further. Even with just the BHs reported in the \Gaia{} performance verification sample \citep{GaiaCollab26}, we can already place constraints on the underlying population and make comparisons to BHs characterized in gravitational wave mergers \citep[e.g.,][]{Shariat26}.

%% Please use the acknowledgment and contribution environments. This will 
%% be anonomyized when the "anonymous" style option is used. 
\begin{acknowledgments}

This project was developed as part of the 2026 \Gaia{} Relay in Santa Barbara, hosted by the Kavli Institute for Theoretical Physics (KITP). This research was supported in part by grant NSF PHY-2309135 to the Kavli Institute for Theoretical Physics (KITP). We thank the organizers and participants of the Pasadena \Gaia{} DR4 hackathon, hosted at the Carnegie Observatories, for exciting discussions and collaboration. 

DMR is supported by NASA Hubble Fellowship grant HST-HF2-51588.001-A awarded by the Space Telescope Science Institute, which is operated by the Association of Universities for Research in Astronomy, Inc., for NASA, under contract NAS5-26555. 
SMS is supported by a graduate fellowship awarded by The Ohio State University.  KZS and CSK are partially supported by NSF grants AST-2307385 and AST-2407206.

This work has made use of data from the European Space Agency (ESA) mission \textit{Gaia} (\url{https://www.cosmos.esa.int/gaia}), processed by the \textit{Gaia} Data Processing and Analysis Consortium (DPAC, \url{https://www.cosmos.esa.int/web/gaia/dpac/consortium}). Funding for the DPAC has been provided by national institutions, in particular the institutions participating in the \textit{Gaia} Multilateral Agreement.

Sure we used AI, that is better than the other way around. Claude Code was used for coding development and text editing. 

\end{acknowledgments}

%\software{ }


%\appendix

%\vspace{1cm}

\bibliography{main}{}
\bibliographystyle{aasjournalv7}

\end{document}